\documentclass[final,11pt]{elsarticle}

\usepackage{verbatim,a4wide}

\usepackage{amsmath}
\usepackage{amssymb}
\usepackage{amsthm}

\usepackage{xcolor}

\usepackage{hyperref}

\usepackage[cp1250]{inputenc}
\usepackage[OT4]{fontenc}
\usepackage[english]{babel}

\usepackage{datetime}

\numberwithin{equation}{section}
\numberwithin{figure}{section}
\numberwithin{table}{section}

\newtheorem{theorem}{Theorem}[section]

\newtheorem{remark}[theorem]{Remark}

\newtheorem{assumption}[theorem]{Assumption}

\newcommand{\p}[1]{\mbox{\textsf{\textup{#1}}}}

\begin{document}

\begin{frontmatter}

\title{On the Bernstein--B\'{e}zier form of Gauss--Legendre polynomials}

\author[A1]{Pawe{\l} Wo\'{z}ny\corref{cor}}
\ead{Pawel.Wozny@cs.uni.wroc.pl}

\author[A1]{Filip Chudy}
\ead{Filip.Chudy@cs.uni.wroc.pl}

\cortext[cor]{Corresponding author.
     \hfill{\color{red}\fbox{{\color{black} Version:} \today, \currenttime}}}

\address[A1]{Institute of Computer Science, University of Wroc{\l}aw,
             ul.~Joliot-Curie 15, 50-383 Wroc{\l}aw, Poland}

\begin{abstract}
We study the Bernstein--B\'{e}zier representation of the Gauss--Legendre
polynomials of degree~$n$. The coefficients of this representation are 
expressed in terms of partial sums of the values of dual Bernstein polynomials 
of degree $n-1$, associated with the classical Legendre inner product, at the 
zeros of the Legendre polynomial of degree $n$. We derive second- and 
third-order recurrence relations for these sums. The results are applied to the 
problem of conversion between the B\'{e}zier and Gauss--Legendre curves. In 
particular, we propose two methods for converting Gauss--Legendre curves into 
B\'{e}zier curves without matrix inversion. Assuming that the Gauss--Legendre 
nodes and weights are known, both the computation of all the coefficients of 
the Bernstein--B\'{e}zier representation and the proposed curve conversion 
algorithms have quadratic computational complexity with respect to $n$.
\end{abstract}

%
%
%
%


\end{frontmatter}

\section{Introduction}                                  \label{S:Introduction}

The Gauss--Legendre polynomials (GL polynomials for short) and the associated 
Gauss--Legendre curves (GL curves for short) were introduced by Moon et 
al.~in~\cite{Moon2023} as an alternative to Bernstein polynomials and 
B\'{e}zier curves, respectively. GL curves have recently been gaining 
popularity in computer-aided design (CAD), in particular in computer-aided 
geometric design (CAGD), due to their very good shape control properties. 
Unlike B\'{e}zier curves, GL curves closely follow their control polygons, 
even at high degrees. Moreover, the edges of a GL control polygon determine the 
tangent vectors of the curve at the Gauss--Legendre nodes.

Several papers concerning GL polynomials and curves have appeared recently. 
In~\cite{Moon2026}, Kim et al. extended the concept of GL curves to allow
direct control of both the hodograph and the interpolation points at the
Gauss--Legendre nodes. Ramanantoanina and Hormann~\cite{RH2026} obtained the
Legendre representation of GL curves and used it to develop a method for
their evaluation. They also introduced a more general family of polynomial
curves, called GL-$k$ curves, and discussed the problem of controlling their
endpoint tangents. In~\cite{CW2026}, new representations of GL polynomials and 
their derivatives in the shifted power basis and in bases related to symmetric 
Jacobi polynomials were given. These representations were used to develop 
methods for single- and multipoint evaluation of GL curves. Two families of 
dual polynomials associated with the GL polynomials were introduced and studied 
in~\cite{W2027}, where the problem of degree reduction of GL curves using dual 
GL polynomials was also considered. Kim et al.~\cite{KSM2026} proposed methods 
for subdivision and degree elevation of GL curves, as well as for conversion 
between GL and B\'{e}zier curves, based on linear transformations of the 
control polygon edges. The same authors~\cite{KSM2026b} studied the so-called
pseudo convex hull property of GL curves and introduced generalized and scaled 
convex hulls.

The problem of conversion between GL and B\'{e}zier curves is of interest since 
many algorithms developed in CAGD are based on the Bernstein--B\'{e}zier 
representation of polynomial curves. An example of an application of the 
conversion of a GL curve into a B\'{e}zier curve can be found 
in~\cite{KSM2026b}, where the convex hull of the B\'{e}zier control polygon is 
used to obtain tighter bounding regions for GL curves.

In this paper, we study the Bernstein--B\'{e}zier (BB) form of GL polynomials. 
Unlike the approach based on collocation matrices discussed in~\cite{KSM2026},
we use the Christoffel--Darboux kernel to establish a relationship between GL
polynomials and dual Bernstein polynomials associated with the classical
Legendre inner product. The coefficients of the BB form of GL polynomials of 
degree $n$ are expressed in terms of partial sums of the values of dual 
Bernstein polynomials of degree $n-1$ at the zeros of the Legendre polynomial 
of degree $n$. We derive second- and third-order recurrence relations satisfied 
by these sums. Based on these results, we propose methods for converting GL 
curves into B\'{e}zier curves without matrix inversion. Assuming that the 
Gauss--Legendre nodes and weights are known, the computation of all the BB 
coefficients and the proposed curve conversion methods require at most a 
quadratic number of arithmetic operations with respect to the degree of the 
polynomials. Our study is of a theoretical nature. The numerical properties of 
the proposed methods require a separate investigation, which is beyond the 
scope of this paper.

The paper is organized as follows. In~\S\ref{S:GL-poly} and~\S\ref{S:DB-poly}, 
we recall the basic properties of GL and dual Bernstein polynomials, 
respectively. Explicit formulas for the coefficients of the BB form of GL 
polynomials are given in~\S\ref{S:BB-GL-form}. In~\S\ref{S:RecRel}, we derive 
second- and third-order recurrence relations for the partial sums occurring in
these formulas and discuss the computational complexity of determining all the 
coefficients. In~\S\ref{S:Applications}, we deal with the problem of conversion 
between B\'{e}zier and GL curves, paying particular attention to the reverse 
conversion, for which two methods based on our results are proposed. Some 
concluding remarks are given in~\S\ref{S:Conclusions}.

\section{Gauss--Legendre polynomials}                       \label{S:GL-poly}

In this section, we recall the definition and some basic properties of the GL 
polynomials introduced in~\cite{Moon2023}.

Let $\Pi_m$ denote the space of polynomials of degree at most $m$ 
($m\in\mathbb N:=\{0,1,2,\ldots\}$; $\Pi_{-1}:=\emptyset$). By 
$P_m\in\Pi_m\setminus\Pi_{m-1}$, we denote the classical Legendre polynomial of 
degree $m$, normalized so that $P_m(1)=1$. It is well known that
\begin{equation}\label{E:Legendre-orth}
\int_{-1}^{1}P_k(x)P_\ell(x)\,\mbox{d}x=
             \frac{2}{2k+1}\delta_{k\ell}\qquad (k,\ell\in\mathbb N),
\end{equation}
where $\delta_{k\ell}$ is the Kronecker delta. The Legendre polynomials satisfy 
the symmetry relation
\begin{equation}\label{E:Legendre-symm}
P_k(-x)=(-1)^kP_k(x)\qquad (k\in\mathbb N).
\end{equation}
For these and other properties of Legendre polynomials, see, e.g.,
\cite[\S8.9]{GR2007}, \cite[\S9.8.3]{KLS2010}, \cite[\S3.3]{STW2011}.

\begin{assumption}\label{A:GL-nodes-weights}
Throughout the paper, $n$ denotes a fixed positive integer. Let
\begin{equation}\label{E:Def-tau_i}
-1<\tau_1<\tau_2<\cdots<\tau_n<1
\end{equation}
be the zeros of the Legendre polynomial $P_n$, and let
\begin{equation}\label{E:Def-omega_i}
\omega_i:=\frac{2}{nP_{n-1}(\tau_i)P'_n(\tau_i)}\qquad (i=1,2,\ldots,n)
\end{equation}
be the corresponding Gauss--Legendre quadrature weights.

We assume that both the nodes $\tau_i$ and the weights $\omega_i$ are known. 
They can be efficiently computed using, for example, the methods proposed 
in~\cite{HT2013,JM2018}.

All computational complexity estimates in this paper are based on the 
assumption of exact arithmetic with unit cost per operation, including square 
root extraction.
\end{assumption}

Note that, in view of~\eqref{E:Legendre-symm}, we have
\begin{equation}\label{E:GL-nodes-weights-symm}
\tau_i=-\tau_{n+1-i},\qquad \omega_i=\omega_{n+1-i}\qquad (1\leq i\leq n).
\end{equation}
Recall that the Gauss--Legendre quadrature formula
\begin{equation*}
\int_{-1}^{1}p(x)\,\mbox{d}x=\sum_{i=1}^{n}\omega_i p(\tau_i)
\end{equation*}
is exact for every polynomial $p\in\Pi_{2n-1}$.

Let us define the polynomials $G^n_i$ $(i=0,1,\ldots,n+1)$ by
\begin{equation}\label{E:Def-G^n_i}
G^n_i(t):=\frac{nP_{n-1}(\tau_i)}{2}
          \int_{-1}^{t}\frac{P_n(x)}{x-\tau_i}\,\mbox{d}x-\frac{1}{2},
\end{equation}
for $i=1,2,\ldots,n$, and
$$
G^n_0(t):=-G^n_{n+1}(t)\equiv\frac{1}{2}.
$$

\begin{remark}\label{R:Legendre-at-GL-nodes}
Let $n>1$. The values $P_{n-1}(\tau_i)$ appearing in~\eqref{E:Def-G^n_i} can be 
computed directly from the Gauss--Legendre nodes and weights. Using the 
well-known identity (see~\cite[Eq.~(8.914.2)]{GR2007})
$$
(1-t^2)P'_n(t)=n[P_{n-1}(t)-tP_n(t)]
$$
and taking into account that $P_n(\tau_i)=0$, we obtain
$$
nP_{n-1}(\tau_i)=(1-\tau_i^2)P'_n(\tau_i).
$$
Hence, by~\eqref{E:Def-omega_i},
$$
[P_{n-1}(\tau_i)]^2=\frac{2(1-\tau_i^2)}{n^2\omega_i}.
$$
Since the leading coefficient of $P_n$ is $2^{-n}\binom{2n}{n}$
(see~\cite[Eq.~(3.170)]{STW2011}), we have
$$
P'_n(\tau_i)=2^{-n}\binom{2n}{n}
        \prod_{\substack{k=1\\k\neq i}}^n(\tau_i-\tau_k)\qquad(1\leq i\leq n).
$$
In view of~\eqref{E:Def-tau_i}, exactly $n-i$ factors in the above product are 
negative. Hence, the sign of $P'_n(\tau_i)$ is $(-1)^{n-i}$. Since 
$1-\tau_i^2>0$, the sign of $P_{n-1}(\tau_i)$ is the same. Consequently,
\begin{equation}\label{E:Legendre-at-GL-nodes}
P_{n-1}(\tau_i)=\frac{(-1)^{n-i}}{n}
                 \sqrt{\frac{2(1-\tau_i^2)}{\omega_i}}\qquad (1\leq i\leq n).
\end{equation}
Formula~\eqref{E:Legendre-at-GL-nodes} also holds for $n=1$, since $P_0(0)=1$, 
$\tau_1=0$ and $\omega_1=2$. Under Assumption~\ref{A:GL-nodes-weights}, each of 
these values can be computed in $O(1)$ time.
\end{remark}

For further use, we introduce the notation
\begin{equation}\label{E:Def-sigma_i}
\sigma_i:=(-1)^{n-i}\sqrt{\frac{1-\tau_i^2}{2\omega_i}}\qquad (1\leq i\leq n).
\end{equation}
Note that, in view of~\eqref{E:Legendre-at-GL-nodes}, 
$\sigma_i=nP_{n-1}(\tau_i)/2$.

The GL polynomials $F^n_i$ are given by
\begin{equation}\label{E:Def-F^n_i}
F^n_i(t):=G^n_i(t)-G^n_{i+1}(t)\qquad (i=0,1,\ldots,n).
\end{equation}
Notice that $G^n_i\in\Pi_n\setminus\Pi_{n-1}$ for $1\leq i\leq n$, and all the 
polynomials $F^n_i\in\Pi_n\setminus\Pi_{n-1}$ as well.

The polynomials $G^n_i$ and $F^n_i$ have the following endpoint properties:
\begin{equation}\label{E:GL-endpoints}
G^n_i(\pm1)=\pm\frac{1}{2},\qquad
F^n_j(-1)=\delta_{j0},\qquad F^n_j(1)=\delta_{jn},
\end{equation}
where $i=1,2,\ldots,n$ and $j=0,1,\ldots,n$.

The following symmetry relations hold:
\begin{equation}\label{E:GL-symm}
G^n_i(t)=-G^n_{n-i+1}(-t),\qquad F^n_j(t)=F^n_{n-j}(-t)
\end{equation}
for $0\leq i\leq n+1$ and $0\leq j\leq n$.

The GL polynomials form a partition of unity, i.e.,
\begin{equation*}
\sum_{i=0}^{n}F^n_i(t)\equiv 1.
\end{equation*}

It has been shown in~\cite[Lemma~3.1]{W2027} that the polynomials
$G^n_0,G^n_1,\ldots,G^n_n$ form a basis of $\Pi_n$, and that any polynomial 
$p\in\Pi_n$ can be written in the form
\begin{equation*}
p(t)=(p(-1)+p(1))G^n_0(t)+\sum_{i=1}^{n}\omega_i p'(\tau_i)G^n_i(t).
\end{equation*}

Similarly, the GL polynomials $F^n_0,F^n_1,\ldots,F^n_n$ form a basis
of $\Pi_n$. For any polynomial $p\in\Pi_n$, we have
\begin{equation*}
p(t)=\sum_{i=0}^{n}c_i F^n_i(t),
\end{equation*}
where
\begin{equation}\label{E:F-representation-coeff}
c_i:=p(-1)+\sum_{j=1}^{i}\omega_j p'(\tau_j)\qquad (0\leq i\leq n).
\end{equation}
See~\cite[Theorem~7]{Moon2023}. Throughout the paper, an empty sum is 
understood to be zero.

\section{Dual Bernstein polynomials}                         \label{S:DB-poly}

The Bernstein basis polynomials $B^n_0,B^n_1,\ldots,B^n_n$ of the space $\Pi_n$ 
are given on the interval $[-1,1]$ by
\begin{equation*}
B^n_i(t):=2^{-n}\binom{n}{i}(1+t)^i(1-t)^{n-i},
\end{equation*}
where $i=0,1,\ldots,n$. For many years, Bernstein polynomials have found
numerous applications in CAGD, numerical analysis and approximation theory. 
See, e.g., \cite{Farin2002,Farouki2012,Bustamante2017}, and the references 
given therein.

The dual Bernstein polynomials associated with the shifted Legendre inner
product on $[0,1]$ were introduced in~\cite{Ciesielski1987}. The more general
case of the shifted Jacobi inner product was studied in~\cite[\S5]{LW2006},
where several explicit representations of these polynomials were given.
Further results concerning dual Bernstein polynomials can be found
in~\cite{CW2018}, as well as in~\cite{CW2021}, where a method for their
fast and accurate evaluation was also proposed.

In this paper, we consider the dual Bernstein polynomials on the interval 
$[-1,1]$ with respect to the Legendre inner product 
(cf.~\eqref{E:Legendre-orth}). Thus, the polynomials
$$
D^n_0,D^n_1,\ldots,D^n_n\in\Pi_n
$$
are defined so that
\begin{equation*}
\int_{-1}^{1}B^n_i(x)D^n_j(x)\,\mbox{d}x=\delta_{ij}
                                           \qquad (0\leq i,j\leq n).
\end{equation*}
Clearly, these polynomials form a basis of $\Pi_n$. They satisfy the symmetry 
relation
\begin{equation}\label{E:D^n_i-symm}
D^n_i(t)=D^n_{n-i}(-t)\qquad (0\leq i\leq n).
\end{equation}

Any polynomial $p\in\Pi_n$ can be written in the BB form,
\begin{equation*}
p(t)=\sum_{i=0}^{n}b_iB^n_i(t),
\end{equation*}
where
\begin{equation*}
b_i:=\int_{-1}^{1}p(x)D^n_i(x)\,\mbox{d}x\qquad (0\leq i\leq n).
\end{equation*}

We now recall two important properties of dual Bernstein polynomials which will 
be useful in the sequel. They follow from the results given 
in~\cite{LW2006,CW2021}, after an appropriate change of variable.

\begin{theorem}[cf.~{\cite[Corollary~5.5]{LW2006}}]\label{T:DB-CD}
The following identity holds:
\begin{equation}\label{E:DB-CD}
\sum_{i=0}^{n}B^n_i(x)D^n_i(t)=
\frac{n+1}{2}\frac{P_{n+1}(x)P_n(t)-P_n(x)P_{n+1}(t)}{x-t},
\end{equation}
where $P_k$ denotes the $k$th Legendre polynomial
(cf.~\S\ref{S:GL-poly}). For $x=t$, the right-hand side is understood in the 
limiting sense.
\end{theorem}

\begin{theorem}[cf.~{\cite[Theorem~4]{CW2021}}]\label{T:DB-rec-1}
The dual Bernstein polynomials satisfy the following first-order
non-homogeneous recurrence relation:
\begin{equation}\label{E:DB-rec-1}
(t-1)(i+1)D^n_i(t)+(t+1)(n-i)D^n_{i+1}(t)=
              a_{ni}\left[(n+1)P_n(t)+(n-2i-1)P_{n+1}(t)\right],
\end{equation}
where $i=0,1,\ldots,n-1$, and
\begin{equation}\label{E:Def-A^n_i}
a_{ni}:=\frac{(-1)^{n-i+1}(n+1)}{2}\binom{n+1}{i+1}.
\end{equation}
\end{theorem}

\section{Bernstein--B\'{e}zier form of GL polynomials}    \label{S:BB-GL-form}

In this section, we give explicit formulas for the coefficients of the BB form 
of the GL polynomials. These coefficients are expressed in terms of the values 
of the dual Bernstein polynomials of degree $n-1$ at the 
zeros~\eqref{E:Def-tau_i} of the Legendre polynomial $P_n$. To this end, we 
first find the BB form of the polynomials $G^n_i$ (see~\S\ref{S:GL-poly}).

\begin{theorem}\label{T:G-BB-form}
Let
\begin{equation}\label{E:G-BB-form}
G^n_i(t)=\sum_{j=0}^{n}g_j^{(i)}B^n_j(t)\qquad (i=0,1,\ldots,n+1).
\end{equation}
Then, for $i=1,2,\ldots,n$, we have
\begin{equation}\label{E:G-BB-coeff}
g_j^{(i)}=\frac{2}{n}\sum_{k=0}^{j-1}D^{n-1}_k(\tau_i)-\frac{1}{2}
                                                        \qquad (0\leq j\leq n).
\end{equation}
For $i=0$ and $i=n+1$, we have
\begin{equation}\label{E:G-BB-coeff-boundary}
g_j^{(0)}=\frac{1}{2},\qquad g_j^{(n+1)}=-\frac{1}{2}\qquad (0\leq j\leq n).
\end{equation}
\end{theorem}

\begin{proof}
Let $i\in\{1,2,\ldots,n\}$. Replacing $n$ by $n-1$ and $t$ by $\tau_i$
in~\eqref{E:DB-CD}, and taking into account that $P_n(\tau_i)=0$, we obtain
$$
\sum_{k=0}^{n-1}D^{n-1}_k(\tau_i)B^{n-1}_k(x)=
\frac{nP_{n-1}(\tau_i)}{2}\frac{P_n(x)}{x-\tau_i}.
$$
Integrating both sides of this identity over $[-1,t]$ and using
\eqref{E:Def-G^n_i}, we get
$$
\sum_{k=0}^{n-1}D^{n-1}_k(\tau_i)
\int_{-1}^{t}B^{n-1}_k(x)\,\mbox{d}x=G^n_i(t)+\frac{1}{2}.
$$
Making use of the well-known formula (cf., e.g., \cite[Eq.~(18)]{Farouki2012})
\begin{equation*}
\int_{-1}^{t}B^{n-1}_k(x)\,\mbox{d}x=\frac{2}{n}\sum_{j=k+1}^{n}B^n_j(t)
                                                      \qquad(0\leq k\leq n-1),
\end{equation*}
we arrive at
$$
G^n_i(t)+\frac{1}{2}=
    \frac{2}{n}\sum_{k=0}^{n-1}D^{n-1}_k(\tau_i)\sum_{j=k+1}^{n}B^n_j(t)=
    \frac{2}{n}\sum_{j=0}^{n}B^n_j(t)\sum_{k=0}^{j-1}D^{n-1}_k(\tau_i).
$$
Hence, in view of the identity
\begin{equation}\label{E:B-partition}
\sum_{j=0}^{n}B^n_j(t)\equiv 1,
\end{equation}
we have
$$
G^n_i(t)=\sum_{j=0}^{n}\left[\frac{2}{n}
                             \sum_{k=0}^{j-1}D^{n-1}_k(\tau_i)-\frac{1}{2}
                       \right]B^n_j(t),
$$
which proves~\eqref{E:G-BB-coeff}.

Formulas~\eqref{E:G-BB-coeff-boundary} follow immediately from the definitions 
of the polynomials $G^n_0$ and $G^n_{n+1}$ and identity~\eqref{E:B-partition}.
\end{proof}

Theorem~\ref{T:G-BB-form} yields the BB form of the GL polynomials.

\begin{theorem}\label{T:F-BB-form}
Let
\begin{equation}\label{E:F-BB-form}
F^n_i(t)=\sum_{j=0}^{n}f_j^{(i)}B^n_j(t)
                                      \qquad (i=0,1,\ldots,n).
\end{equation}
Then, for $i=1,2,\ldots,n-1$, we have
\begin{equation*}
f_j^{(i)}=\frac{2}{n}\sum_{k=0}^{j-1}
\left[D^{n-1}_k(\tau_i)-D^{n-1}_k(\tau_{i+1})\right]
                                      \qquad (0\leq j\leq n).
\end{equation*}
For $i=0$ and $i=n$, we have
$$
f_j^{(0)}=1-\frac{2}{n}\sum_{k=0}^{j-1}D^{n-1}_k(\tau_1),\qquad
f_j^{(n)}=\frac{2}{n}\sum_{k=0}^{j-1}D^{n-1}_k(\tau_n),
$$
where $j=0,1,\ldots,n$.
\end{theorem}

\begin{proof}
Using~\eqref{E:Def-F^n_i} and~\eqref{E:G-BB-form}, we obtain
$$
F^n_i(t)=G^n_i(t)-G^n_{i+1}(t)=
                     \sum_{j=0}^{n}\left(g_j^{(i)}-g_j^{(i+1)}\right)B^n_j(t)                                                
$$
for $i=0,1,\ldots,n$. Thus,
\begin{equation*}
f_j^{(i)}=g_j^{(i)}-g_j^{(i+1)}\qquad (0\leq i,j\leq n).
\end{equation*}
The desired formulas now follow from~\eqref{E:G-BB-coeff}
and~\eqref{E:G-BB-coeff-boundary}.
\end{proof}

Finally, let us note that the coefficients of the BB forms of the polynomials 
$G^n_i$ and $F^n_i$ satisfy the symmetry relations
\begin{align*}
g_j^{(i)}&=-g_{n-j}^{(n+1-i)}\qquad (0\leq i\leq n+1;\ 0\leq j\leq n),\\
f_j^{(i)}&=f_{n-j}^{(n-i)}\qquad (0\leq i,j\leq n).                                              
\end{align*}
These relations follow immediately from~\eqref{E:GL-symm}, \eqref{E:G-BB-form} 
and~\eqref{E:F-BB-form}, in view of the symmetry property of the Bernstein 
polynomials,
$$
B^n_j(t)=B^n_{n-j}(-t)\qquad (0\leq j\leq n),
$$
and the uniqueness of the BB representation.

\section{Recurrence relations}                                \label{S:RecRel}

According to Theorems~\ref{T:G-BB-form} and~\ref{T:F-BB-form},
the coefficients $g_j^{(i)}$ and $f_j^{(i)}$ can be expressed in terms
of sums of the form
\begin{equation}\label{E:Def-s_j}
s_j^{(i)}:=\sum_{k=0}^{j-1}D^{n-1}_k(\tau_i)
                                       \qquad (1\leq i\leq n;\ 0\leq j\leq n).
\end{equation}

First, let us note some properties of the sums~\eqref{E:Def-s_j}. In view 
of~\eqref{E:GL-endpoints}, \eqref{E:G-BB-form} and~\eqref{E:G-BB-coeff}, and 
taking into account that $B^n_j(1)=\delta_{jn}$, we have
\begin{equation}\label{E:s-endpoints}
s_0^{(i)}=0,\qquad s_n^{(i)}=\frac{n}{2}\qquad (1\leq i\leq n).
\end{equation}
Next, using the symmetry relations~\eqref{E:GL-nodes-weights-symm}
and~\eqref{E:D^n_i-symm}, as well as~\eqref{E:s-endpoints}, we obtain
$$
s_j^{(i)}=\sum_{k=0}^{j-1}D^{n-1}_{n-1-k}(\tau_{n+1-i})
         =\sum_{k=n-j}^{n-1}D^{n-1}_k(\tau_{n+1-i})
         =\frac{n}{2}-s_{n-j}^{(n+1-i)}.
$$
Thus, the following symmetry relation holds:
\begin{equation}\label{E:s-symm}
s_j^{(i)}+s_{n-j}^{(n+1-i)}=\frac{n}{2}\qquad (1\leq i\leq n;\ 0\leq j\leq n).
\end{equation}

In this section, we show that these sums satisfy several recurrence relations 
with respect to the index $j$. Let $i\in\{1,2,\ldots,n\}$ be fixed.

Clearly, we have the first-order non-homogeneous recurrence relation
\begin{equation}\label{E:s-rec-1}
s_{j+1}^{(i)}-s_j^{(i)}=D^{n-1}_j(\tau_i)
                                      \qquad (0\leq j\leq n-1),
\end{equation}
with the initial value $s_0^{(i)}=0$.

Theorem~\ref{T:DB-rec-1} leads to the following result.

\begin{theorem}\label{T:s-rec-2}
The following second-order non-homogeneous recurrence relation holds:
\begin{equation}\label{E:s-rec-2}
\sum_{k=0}^{2}A_k(j)s_{j+k}^{(i)}=n\sigma_id_j\qquad (0\leq j\leq n-2),
\end{equation}
where $\sigma_i$ is given by~\eqref{E:Def-sigma_i},
$$
A_0(j):=(1-\tau_i)(j+1),\qquad 
A_1(j):=(2j+2-n)\tau_i-n,\qquad
A_2(j):=(1+\tau_i)(n-j-1),
$$
and
\begin{equation}\label{E:Def-d_j}
d_j:=(-1)^{n-j}\binom{n}{j+1}.
\end{equation}
The initial values are given by
\begin{equation}\label{E:s-init-01}
s_0^{(i)}=0,\qquad
s_1^{(i)}=\frac{(-1)^{n-1}\sigma_i}{1+\tau_i}.
\end{equation}
\end{theorem}

\begin{proof}
Replacing $n$ by $n-1$, $i$ by $j$ and $t$ by $\tau_i$ in~\eqref{E:DB-rec-1} 
and~\eqref{E:Def-A^n_i}, and taking into account that $P_n(\tau_i)=0$, we 
obtain
$$
(\tau_i-1)(j+1)D^{n-1}_j(\tau_i)+(1+\tau_i)(n-j-1)D^{n-1}_{j+1}(\tau_i)=
                                 \frac{n^2}{2}d_jP_{n-1}(\tau_i)=n\sigma_id_j.
$$
Using~\eqref{E:s-rec-1}, we get~\eqref{E:s-rec-2}.

The first initial value is given by~\eqref{E:s-endpoints}. Replacing $n$ by 
$n-1$ and putting $x=-1$ and $t=\tau_i$ in~\eqref{E:DB-CD}, and taking into 
account that $B^{n-1}_k(-1)=\delta_{k0}$, $P_n(-1)=(-1)^n$ 
(cf.~\eqref{E:Legendre-symm}) and $P_n(\tau_i)=0$, we obtain
$$
s_1^{(i)}=D^{n-1}_0(\tau_i)=\frac{(-1)^{n-1}n}{2(1+\tau_i)}P_{n-1}(\tau_i)
=\frac{(-1)^{n-1}\sigma_i}{1+\tau_i},
$$
which completes the proof.
\end{proof}

Under Assumption~\ref{A:GL-nodes-weights}, the value of $\sigma_i$ can be
computed in $O(1)$ time using~\eqref{E:Def-sigma_i}. Thus, the initial
values~\eqref{E:s-init-01} can also be computed in $O(1)$ time for a given $i$.

The coefficients $d_j$ given by~\eqref{E:Def-d_j} satisfy the simple recurrence 
relation
\begin{equation}\label{E:d_j-rec}
(j+2)d_{j+1}+(n-j-1)d_j=0\qquad (0\leq j\leq n-2),
\end{equation}
with the initial value $d_0=(-1)^nn$. This property allows us to eliminate the 
non-homogeneous term in~\eqref{E:s-rec-2}. 

\begin{theorem}\label{T:s-rec-3}
The sums $s_j^{(i)}$ satisfy the third-order homogeneous recurrence relation
\begin{equation}\label{E:s-rec-3}
\sum_{k=0}^{3}B_k(j)s_{j+k}^{(i)}=0\qquad (0\leq j\leq n-3),
\end{equation}
where
\begin{align*}
B_0(j)&:=(1-\tau_i)(j+1)(n-j-1),&
B_1(j)&:=-B_0(j)-C(j),\\
B_2(j)&:=C(j)-B_3(j),&
B_3(j)&:=(1+\tau_i)(j+2)(n-j-2),
\end{align*}
and
\begin{equation*}
C(j):=(1+\tau_i)(n-j-1)^2+(\tau_i-1)(j+2)^2.
\end{equation*}
The initial values $s_0^{(i)}$ and $s_1^{(i)}$ are given 
by~\eqref{E:s-init-01}, while, for $n\geq2$,
\begin{equation}\label{E:s-init-2}
s_2^{(i)}=\frac{s_1^{(i)}}{n-1}\left(\frac{2}{1+\tau_i}-n^2+n-2\right).
\end{equation}
\end{theorem}

\begin{proof}
Writing~\eqref{E:s-rec-2} for the indices $j$ and $j+1$, multiplying the 
resulting identities by $n-j-1$ and $j+2$, respectively, and adding them, in 
view of~\eqref{E:d_j-rec}, we obtain
\begin{align*}
&(n-j-1)A_0(j)s_j^{(i)}+
\left[(n-j-1)A_1(j)+(j+2)A_0(j+1)\right]s_{j+1}^{(i)}\\
&\qquad\qquad+\left[(n-j-1)A_2(j)+(j+2)A_1(j+1)\right]s_{j+2}^{(i)}
+(j+2)A_2(j+1)s_{j+3}^{(i)}=0.
\end{align*}
After some simplifications, we arrive at~\eqref{E:s-rec-3}. 
Formula~\eqref{E:s-init-2} follows from~\eqref{E:s-rec-2} for $j=0$
and~\eqref{E:s-init-01}.
\end{proof}

\begin{remark}\label{R:s-rec}
Using the third-order homogeneous recurrence relation for dual Bernstein 
polynomials given in~\cite[Corollary~7]{CW2021}, one can obtain a fourth-order 
homogeneous recurrence relation for their partial sums. In our case, however, 
the property $P_n(\tau_i)=0$ allows us to obtain a homogeneous recurrence 
relation of order three.

Note that the coefficients $A_k(j)$ ($k=0,1,2$) and $B_k(j)$ ($k=0,1,2,3$) are 
polynomials in $j$ of degree at most one and two, respectively.
\end{remark}

In view of the symmetry relation~\eqref{E:s-symm}, it suffices to compute
the sums $s_j^{(i)}$ for $1\leq i\leq n$ and $1\leq j\leq\lfloor n/2\rfloor$.

Under Assumption~\ref{A:GL-nodes-weights}, the sums~\eqref{E:Def-s_j}
for a fixed $i$ can be computed in $O(n)$ time using
either~\eqref{E:s-rec-2} or~\eqref{E:s-rec-3}. Consequently, the
computation of all the coefficients of the BB forms of all the polynomials
$G_i^n$ and $F_i^n$ requires $O(n^2)$ arithmetic operations.
Since the total number of these coefficients is of order $n^2$, the running 
time is asymptotically optimal for their explicit computation.

\begin{remark}
In view of~\eqref{E:s-endpoints}, we have $s_n^{(i)}=n/2$ $(1\leq i\leq n)$. In 
fact, a more general identity holds:
$$
\sum_{k=0}^{n}D_k^n(t)=\frac{n+1}{2}\qquad(n\in\mathbb{N},\; t\in\mathbb{R}).
$$
This follows from~\cite[Theorem~5.1]{LW2006}. We omit the proof.
\end{remark}

\section{Applications}                                  \label{S:Applications}

In this section, we deal with the problem of conversion between parametric
B\'{e}zier and Gauss--Legendre curves. We denote by $\mathbb E^d$ the 
$d$-dimensional Euclidean space of points and by $\mathbb R^d$ the associated 
vector space.

Let $\p{W}_0,\p{W}_1,\ldots,\p{W}_n\in\mathbb E^d$ be the control points of
the B\'{e}zier curve of degree $n$,
\begin{equation}\label{E:Bezier-curve}
\p{P}_n(t):=\sum_{i=0}^n B^n_i(t)\p{W}_i\qquad (t\in[-1,1]).
\end{equation}
B\'{e}zier curves are among the fundamental tools of CAD and CAGD. They have 
numerous applications in geometric modelling and computer graphics (see, e.g.,
\cite{Farin2002,Farouki2012}).

Similarly, given the control points
$\p{V}_0,\p{V}_1,\ldots,\p{V}_n\in\mathbb E^d$, we define the Gauss--Legendre 
curve of degree $n$ by
\begin{equation}\label{E:GL-curve}
\p{Q}_n(t):=\sum_{i=0}^n F^n_i(t)\p{V}_i\qquad (t\in[-1,1]).
\end{equation}
Note that both curves interpolate their first and last control points, i.e.,
\begin{align*}
\p{P}_n(-1)&=\p{W}_0,\qquad \p{P}_n(1)=\p{W}_n,\\
\p{Q}_n(-1)&=\p{V}_0,\qquad \p{Q}_n(1)=\p{V}_n.
\end{align*}

In contrast to B\'{e}zier curves, GL curves do not have the convex hull
property. However, their so-called pseudo convex hull property was studied
in~\cite{KSM2026b}.

The problem of conversion between the BB and GL representations of a polynomial 
curve was also considered in~\cite[\S4]{KSM2026}, where collocation matrices 
and linear transformations of the control polygon edges were used. The 
conversion of a B\'{e}zier curve into a GL curve is straightforward in view of 
formula~\eqref{E:F-representation-coeff}. 

The reverse conversion is more involved. The approach of~\cite{KSM2026} 
requires the inversion of either a collocation matrix or an edge transformation 
matrix. We propose two methods based on the results obtained 
in~\S\ref{S:BB-GL-form} and~\S\ref{S:RecRel} that avoid matrix inversion.

\subsection{Conversion of a B\'{e}zier curve into a GL curve}
                                                        \label{S:Bezier-to-GL}

Given the control points $\p{W}_0,\p{W}_1,\ldots,\p{W}_n$ of the
B\'{e}zier curve~\eqref{E:Bezier-curve}, we want to find the control points
$\p{V}_0,\p{V}_1,\ldots,\p{V}_n$ of the GL curve~\eqref{E:GL-curve} such
that
$$
\p{Q}_n(t)=\p{P}_n(t)\qquad (t\in[-1,1]).
$$
According to~\eqref{E:F-representation-coeff}, we have
$$
\p{V}_i=\p{P}_n(-1)+\sum_{j=1}^i\omega_j\p{P}'_n(\tau_j)
                                           \qquad (0\leq i\leq n).
$$
Using the well-known formula for the derivatives of the Bernstein
polynomials,
$$
\frac{\mbox{d}}{\mbox{d}t}B^n_i(t)=
                         \frac{n}{2}\left[B^{n-1}_{i-1}(t)-B^{n-1}_i(t)\right]
                         \qquad (0\leq i\leq n),
$$
($B^{n-1}_{-1}\equiv B^{n-1}_n\equiv 0$), we can express the vector
$\p{P}'_n(t)\in\mathbb R^d$ in the form
$$
\p{P}'_n(t)=\frac{n}{2}\sum_{k=0}^{n-1}B^{n-1}_k(t)(\p{W}_{k+1}-\p{W}_k).
$$
Hence,
\begin{equation}\label{E:Bezier-to-GL}
\p{V}_i=\p{W}_0+\frac{n}{2}\sum_{j=1}^i\omega_j
                        \sum_{k=0}^{n-1}B^{n-1}_k(\tau_j)(\p{W}_{k+1}-\p{W}_k)
\end{equation}
for $i=0,1,\ldots,n$.

For computational purposes, we can rewrite~\eqref{E:Bezier-to-GL} in the form
\begin{equation}\label{E:Bezier-to-GL-rec}
\p{V}_i=\p{V}_{i-1}+\frac{n\omega_i}{2}
                       \sum_{k=0}^{n-1}B^{n-1}_k(\tau_i)(\p{W}_{k+1}-\p{W}_k),
\end{equation}
where $i=1,2,\ldots,n$, with the initial value $\p{V}_0=\p{W}_0$. Note that 
$\p{V}_n=\p{W}_n$.

The symmetry properties of the Gauss--Legendre nodes and weights, as well as 
those of the Bernstein polynomials, allow us to compute the control points of 
the GL curve starting from both ends of the control polygon. Replacing $i$ by 
$n+1-i$ in~\eqref{E:Bezier-to-GL-rec} and making use
of~\eqref{E:GL-nodes-weights-symm} and the identity
$$
B^{n-1}_i(-t)=B^{n-1}_{n-i-1}(t)\qquad (0\leq i\leq n-1),
$$
we obtain the backward recurrence relation
\begin{equation}\label{E:Bezier-to-GL-rec-back}
\p{V}_{n-i}=\p{V}_{n-i+1}-\frac{n\omega_i}{2}
                \sum_{k=0}^{n-1}B^{n-1}_k(\tau_i)(\p{W}_{n-k}-\p{W}_{n-k-1})
\end{equation}
for $1\leq i\leq n$.
We can use the forward recurrence relation~\eqref{E:Bezier-to-GL-rec} for
$1\leq i\leq\lfloor n/2\rfloor$, with the initial value
$\p{V}_0=\p{W}_0$, and the backward recurrence
relation~\eqref{E:Bezier-to-GL-rec-back} for
$1\leq i\leq\lfloor(n-1)/2\rfloor$, with the initial value
$\p{V}_n=\p{W}_n$. When evaluating the sums
in~\eqref{E:Bezier-to-GL-rec} and~\eqref{E:Bezier-to-GL-rec-back} directly,
it suffices to compute the values of the Bernstein polynomials at
$\lfloor n/2\rfloor$ Gauss--Legendre nodes. The scalar coefficients
$$
\frac{n\omega_i}{2}B^{n-1}_k(\tau_i)\qquad (0\leq k\leq n-1)
$$
can be used in both recurrence relations~\eqref{E:Bezier-to-GL-rec}
and~\eqref{E:Bezier-to-GL-rec-back} for a given $i$
($1\leq i\leq\lfloor(n-1)/2\rfloor$).

\begin{remark}
Using the linear-time geometric algorithm for computing a point on a B\'{e}zier 
curve proposed in~\cite[\S2]{WC2020}, we can evaluate the vector 
$\p{P}'_n(\tau_i)$ for a given $i$ ($1\leq i\leq n$) in 
$O(dn)$ time. Thus, under Assumption~\ref{A:GL-nodes-weights}, the
computational complexity of the conversion based on the
recurrence relations~\eqref{E:Bezier-to-GL-rec} 
and~\eqref{E:Bezier-to-GL-rec-back} is $O(dn^2)$.
\end{remark}

\subsection{Conversion of a GL curve into a B\'{e}zier curve}
                                                        \label{S:GL-to-Bezier}

The results of~\S\ref{S:BB-GL-form} allow us to express the control points of 
the B\'{e}zier curve~\eqref{E:Bezier-curve} in terms of those of the GL 
curve~\eqref{E:GL-curve}. Since both the Bernstein and GL polynomials form 
partitions of unity, it follows from~\eqref{E:F-BB-form} and the uniqueness of 
the BB representation that
$$
\sum_{i=0}^n f_j^{(i)}=1\qquad (0\leq j\leq n).
$$
Substituting~\eqref{E:F-BB-form} into~\eqref{E:GL-curve} and changing the order 
of summation, we obtain
$$
\p{Q}_n(t)=\sum_{i=0}^n\sum_{j=0}^n f_j^{(i)}B_j^n(t)\p{V}_i
                          =\sum_{j=0}^n B_j^n(t)\sum_{i=0}^n f_j^{(i)}\p{V}_i.
$$
Thus, the control points of the B\'{e}zier representation of the GL curve are 
given by
\begin{equation}\label{E:GL-to-Bezier}
\p{W}_j=\sum_{i=0}^n f_j^{(i)}\p{V}_i\qquad (0\leq j\leq n).
\end{equation}
Formula~\eqref{E:GL-to-Bezier} expresses the control points of the B\'{e}zier 
curve as barycentric combinations of those of the GL curve. These combinations 
need not be convex, since some of the coefficients $f_j^{(i)}$ may be negative. 
For example, for $n=2$, Theorem~\ref{T:F-BB-form} gives
$$
f_1^{(0)}=f_1^{(2)}=\frac{1-\sqrt{3}}{2}<0,\qquad f_1^{(1)}=\sqrt{3}.
$$

The conversion of a GL curve into a B\'{e}zier curve is also useful in 
constructing bounding regions for GL curves. In particular, 
in~\cite[\S5]{KSM2026b}, the intersection of the scaled convex hull of a GL 
control polygon with the convex hull of the corresponding B\'{e}zier control 
polygon is used to obtain tighter bounding regions.

In view of Theorem~\ref{T:F-BB-form} and definition~\eqref{E:Def-s_j}, we can 
rewrite~\eqref{E:GL-to-Bezier} in the form
$$
\p{W}_j=\left(1-\frac{2}{n}s_j^{(1)}\right)\p{V}_0+\frac{2}{n}\sum_{i=1}^{n-1}
        \left(s_j^{(i)}-s_j^{(i+1)}\right)\p{V}_i+\frac{2}{n}s_j^{(n)}\p{V}_n.
$$
After rearranging the terms, we arrive at
\begin{equation}\label{E:GL-to-Bezier-s}
\p{W}_j=\p{V}_0+\frac{2}{n}\sum_{i=1}^ns_j^{(i)}(\p{V}_i-\p{V}_{i-1})
                                                       \qquad (0\leq j\leq n).
\end{equation}
It follows from~\eqref{E:s-endpoints} that $\p{W}_0=\p{V}_0$ and
$\p{W}_n=\p{V}_n$.

Based on~\eqref{E:GL-to-Bezier-s}, we propose two methods for computing the 
control points of the B\'{e}zier curve.

\subsubsection{Recurrence relations for the control points}
                                                    \label{S:GL-to-Bezier-rec}

Writing~\eqref{E:GL-to-Bezier-s} for consecutive indices $j$ and $j+1$ and 
using~\eqref{E:s-rec-1}, we obtain the forward recurrence relation
\begin{equation}\label{E:GL-to-Bezier-rec}
\p{W}_{j+1}=\p{W}_j+\frac{2}{n}
                          \sum_{i=1}^nD_j^{n-1}(\tau_i)(\p{V}_i-\p{V}_{i-1})
\end{equation}
for $0\leq j\leq n-1$, with the initial value $\p{W}_0=\p{V}_0$.

Replacing $j$ by $n-j-1$ in~\eqref{E:GL-to-Bezier-rec} and making use of the 
symmetry relations~\eqref{E:GL-nodes-weights-symm} and~\eqref{E:D^n_i-symm}, we 
arrive at the backward recurrence relation
\begin{equation}\label{E:GL-to-Bezier-rec-back}
\p{W}_{n-j-1}=\p{W}_{n-j}-\frac{2}{n}
                     \sum_{i=1}^nD_j^{n-1}(\tau_i)(\p{V}_{n-i+1}-\p{V}_{n-i})
\end{equation}
for $0\leq j\leq n-1$, with the initial value $\p{W}_n=\p{V}_n$.

As in~\S\ref{S:Bezier-to-GL}, the control points can be computed starting from 
both ends of the control polygon. We can use~\eqref{E:GL-to-Bezier-rec} for 
$0\leq j\leq\lfloor n/2\rfloor-1$ and~\eqref{E:GL-to-Bezier-rec-back} for
$0\leq j\leq\lfloor(n-1)/2\rfloor-1$. The values $D_j^{n-1}(\tau_i)$ 
($1\leq i\leq n$) can be used in both recurrence relations for a given $j$
($0\leq j\leq\lfloor(n-1)/2\rfloor-1$). Note that this method does not require 
the computation of the sums~\eqref{E:Def-s_j}.

\begin{remark}
Using one of the methods proposed in~\cite[\S3]{CW2021}, we can evaluate all 
the dual Bernstein polynomials of degree $n-1$ at a given node $\tau_i$ 
($1\leq i\leq n$) in $O(n)$ time. Under Assumption~\ref{A:GL-nodes-weights}, 
all the control points of the B\'{e}zier curve can therefore be computed
using~\eqref{E:GL-to-Bezier-rec} and~\eqref{E:GL-to-Bezier-rec-back} in 
$O(dn^2)$ time.
\end{remark}

\subsubsection{Recurrence relations for the partial sums}
                                                      \label{S:GL-to-Bezier-s}

An alternative method computes the control points directly 
from~\eqref{E:GL-to-Bezier-s}, with the sums $s_j^{(i)}$ evaluated recursively.

The symmetry relation~\eqref{E:s-symm} allows us to obtain the following
counterpart of~\eqref{E:GL-to-Bezier-s}:
\begin{equation}\label{E:GL-to-Bezier-s-back}
\p{W}_{n-j}=\p{V}_n-\frac{2}{n}\sum_{i=1}^ns_j^{(i)}(\p{V}_{n-i+1}-\p{V}_{n-i})
\end{equation}
for $0\leq j\leq n$.

Since the first and last control points are known, it suffices to
use~\eqref{E:GL-to-Bezier-s} for $1\leq j\leq\lfloor n/2\rfloor$
and~\eqref{E:GL-to-Bezier-s-back} for $1\leq j\leq\lfloor(n-1)/2\rfloor$.
The same sums $s_j^{(i)}$ ($1\leq i\leq n$) can be used in both formulas for 
a given $j$ ($1\leq j\leq\lfloor(n-1)/2\rfloor$).

\begin{remark}
The sums $s_j^{(i)}$ can be computed using either the second-order
non-homogeneous recurrence relation~\eqref{E:s-rec-2} or the third-order
homogeneous recurrence relation~\eqref{E:s-rec-3}. As shown
in~\S\ref{S:RecRel}, under Assumption~\ref{A:GL-nodes-weights}, the
computation of these sums for all $i$ and $j$ requires $O(n^2)$
arithmetic operations. Hence, the conversion based on
formulas~\eqref{E:GL-to-Bezier-s} and~\eqref{E:GL-to-Bezier-s-back}
can be performed in $O(dn^2)$ time.
\end{remark}

\section{Conclusions}                                    \label{S:Conclusions}

We have obtained explicit formulas for the coefficients of the
Bernstein--B\'{e}zier form of the Gauss--Legendre polynomials $F_i^n$. To this 
end, we first found the Bernstein--B\'{e}zier form of the polynomials $G_i^n$. 
The coefficients in both representations are expressed in terms of partial sums 
of the values of dual Bernstein polynomials associated with the classical 
Legendre inner product, evaluated at the Gauss--Legendre nodes.

For these sums, we have derived a second-order non-homogeneous recurrence 
relation and a third-order homogeneous one. Assuming that the Gauss--Legendre 
nodes and weights are known, either of these relations allows us to compute all 
the coefficients of the Bernstein--B\'{e}zier form of the Gauss--Legendre 
polynomials in quadratic time, without evaluating the dual Bernstein 
polynomials.

The conversion of a B\'{e}zier curve into a Gauss--Legendre curve is
straightforward in view of the known formulas for the coefficients of the 
Gauss--Legendre representation. The reverse conversion is more involved. To 
perform it, we have proposed two methods based on our results. The first uses 
recurrence relations for the control points, while the second relies on 
recurrence relations for the aforementioned partial sums. Neither method 
requires matrix inversion. In each case, symmetry allows us to reuse the scalar 
coefficients when computing the control points from both ends of the control 
polygon. Under the same assumption, all the proposed conversion methods have 
quadratic computational complexity with respect to the degree of the curve.

The present paper is of a theoretical nature. The numerical properties of the 
proposed methods remain to be investigated. As the construction of accurate 
algorithms for evaluating dual Bernstein polynomials in~\cite[\S3]{CW2021} 
suggests, such an investigation is a non-trivial task and requires a separate 
study.

\section*{Acknowledgments}

The authors would like to express their gratitude to Professor Stanis{\l}aw
Lewanowicz for many interesting discussions and valuable comments concerning 
this research.

\bibliographystyle{elsart-num-sort}
\biboptions{sort&compress}
\bibliography{GL-BB-form}

\end{document}